\IfFileExists{venue_preamble.tex}{\def\VenueMode{1}
  \input{venue_preamble}
}{\documentclass[11pt]{article}
  \usepackage[margin=1in]{geometry}
}

\usepackage{tikz}
\usepackage[T1]{fontenc}
\usepackage{microtype}
\usepackage{amsmath}
\usepackage{amssymb}
\usepackage{amsthm}
\usepackage{aliascnt}
\usepackage{mathtools}
\usepackage{graphicx}
\usepackage{booktabs}
\usepackage{xcolor}
\usepackage{hyperref}
\usepackage[nameinlink,capitalize,noabbrev]{cleveref}

\ifdefined\VenueMode
\else
  \hypersetup{
    colorlinks=true,
    citecolor=blue!50!black,
    linkcolor=blue!50!black,
    urlcolor=blue!50!black
  }
\fi

\graphicspath{{figures/}}
\allowdisplaybreaks

\newcommand{\R}{\mathbb{R}}

\newcommand{\E}{\mathbb{E}}
\newcommand{\norm}[1]{\left\lVert #1 \right\rVert}
\newcommand{\abs}[1]{\left\lvert #1 \right\rvert}

\DeclareMathOperator{\rank}{rank}

\DeclareMathOperator{\diag}{diag}
\DeclareMathOperator{\supp}{supp}

\theoremstyle{plain}
\newtheorem{theorem}{Theorem}[section]
\newaliascnt{lemma}{theorem}
\newtheorem{lemma}[lemma]{Lemma}
\aliascntresetthe{lemma}
\newaliascnt{proposition}{theorem}
\newtheorem{proposition}[proposition]{Proposition}
\aliascntresetthe{proposition}
\newaliascnt{corollary}{theorem}
\newtheorem{corollary}[corollary]{Corollary}
\aliascntresetthe{corollary}
\newaliascnt{conjecture}{theorem}

\aliascntresetthe{conjecture}

\theoremstyle{definition}
\newaliascnt{definition}{theorem}

\aliascntresetthe{definition}
\newaliascnt{assumption}{theorem}

\aliascntresetthe{assumption}
\newaliascnt{example}{theorem}

\aliascntresetthe{example}

\theoremstyle{remark}
\newaliascnt{remark}{theorem}

\aliascntresetthe{remark}

\newcommand{\IP}{\mathrm{IP}}
\newcommand{\PHcc}{\mathsf{PH}^{\mathrm{cc}}}
\newcommand{\PSPACEcc}{\mathsf{PSPACE}^{\mathrm{cc}}}
\newcommand{\F}{\mathbb{F}}
\newcommand{\Rig}[2]{R_{#1}^{#2}}

\newcommand{\citelines}[3]{\href{#1\#L#2-L#3}{lines~#2--#3}}

\definecolor{ink}{HTML}{16465A}
\definecolor{accent}{HTML}{A04222}
\newcommand{\PaperTitle}{\texorpdfstring{Separating $\PHcc$ from $\PSPACEcc$ via Walsh--Hadamard Rigidity}{Separating PH\textasciicircum{}cc from PSPACE\textasciicircum{}cc via Walsh--Hadamard Rigidity}}
\newcommand{\AuthorCao}{Yang Cao}
\newcommand{\AuthorQi}{Haoran Qi}
\newcommand{\AuthorWang}{Hanzhi Wang}
\newcommand{\PaperAuthors}{\AuthorCao\thanks{\texttt{yangcao@psu.edu}. Pennsylvania State University.} \and \AuthorQi\thanks{Jilin University.} \and \AuthorWang\thanks{Tsinghua University.}}
\newcommand{\PaperPdfAuthors}{\AuthorCao, \AuthorQi, \AuthorWang}
\newcommand{\PaperDate}{}

\newif\ifPaperPrintReferences
\PaperPrintReferencestrue

\title{\PaperTitle\thanks{See \url{https://github.com/Gunale0926/walsh-rigidity-lean} for Lean~4 proofs.}}
\author{\PaperAuthors}
\date{\PaperDate}
\hypersetup{pdftitle={\PaperTitle},pdfauthor={\PaperPdfAuthors}}

\providecommand{\PaperMakeTitle}{\maketitle}
\ifdefined\VenueMode\else
  \AddToHook{cmd/thebibliography/after}{\setlength{\itemsep}{0pt}}
\fi
\providecommand{\PaperPrintBibliography}{\ifPaperPrintReferences
    \bibliographystyle{alpha}
    \bibliography{references}
  \fi}
\providecommand{\PaperEndMatter}{}

\begin{document}

\PaperMakeTitle

\begin{abstract}
We prove that inner product modulo two satisfies $\IP\notin\PHcc$ and hence $\PHcc\subsetneq\PSPACEcc$ in two-party communication complexity. Over any field of characteristic different from two, reducing the rank of the Walsh--Hadamard matrix of order $N=2^n$ to at most $2^{\sqrt n}$ requires changing a constant fraction of its entries. This Razborov rigidity bound implies the separation. For every fixed $0<\alpha<1$, reducing the rank to at most $N^\alpha$ requires $N^{1+\sqrt{1-\alpha^2}-o(1)}$ changes, polynomially more than the classical rigidity benchmark $N^{2-\alpha+o(1)}$. Reducing the rank to $N/2$ takes only $O(N)$ changes, but any fixed smaller positive rank fraction costs $N2^{\Omega(\sqrt n)}$. Over $\F_3$, the cost of reaching rank at most $N2^{-d}$ is $N2^{\Theta(\sqrt{nd})}$ for $2\le d\le n$.

\end{abstract}

\clearpage

\section{Introduction}
\label{sec:introduction}

We prove the long-standing conjecture that inner product modulo two, $\IP_n(x,y)=x\cdot y\bmod 2$, lies in $\PSPACEcc\setminus\PHcc$.

The communication polynomial hierarchy $\PHcc$~\cite{bfs86} uses constant-depth unbounded-fan-in AND/OR formulas of size $2^{(\log n)^{O(1)}}$ on rectangles $X\times Y\subseteq\F_2^n\times\F_2^n$ and their complements. Polylogarithmic depth at the same size gives $\PSPACEcc$~\cite[Definition~7.3]{rs10}.

Thus even separate preprocessing of $x,y$ cannot put $\IP$ in $\mathrm{AC}^0$~\cite[p.~17:2]{fik+20}. Each local bit tests a rectangle, and a constant-depth circuit of polynomial size unfolds to a polynomial-size formula.

In 2016 even the Arthur--Merlin subclass lacked explicit lower bounds~\cite[p.~86:2]{gpw16}. Gavinsky~\cite{gav21} excluded $\IP$ from a restricted version (SLAM). Two majority layers suffice for $\IP$ at polynomial size on $x_i y_i$, their negations and constants~\cite[Theorem~5.5]{wun26}.

In 1989, Razborov~\cite[Remark~3]{raz89} proposed separating $\PHcc$ from $\PSPACEcc$ via rigidity of the communication matrix of $\IP_n$. In signs, this is the Walsh--Hadamard matrix $H_n(x,y)=(-1)^{x\cdot y}$.

Write $N\coloneqq 2^n$ and take logarithms to base two. For an $N\times N$ matrix $M$ over a field $K$, Valiant~\cite[Section~6]{val77} defined the \emph{rigidity} of $M$ at rank $r$ by
\begin{align*}
\Rig{M}{K}(r)&\coloneqq\min_{\rank_K A\le r}\abs{\{(x,y):A(x,y)\ne M(x,y)\}}.
\end{align*}
We allow arbitrary changes in $K$ and real thresholds $r\ge0$, so $\Rig{M}{K}(r)=\Rig{M}{K}(\lfloor r\rfloor)$. In characteristic two $H_n$ is all ones.

\begin{theorem}[Explicit Razborov rigidity]\label{thm:rigidity}
For every field $K$ of characteristic different from two and every $n\ge100$,
\begin{align*}
\Rig{H_n}{K}(2^{\sqrt n})&>\frac{N^2}{512}.
\end{align*}
\end{theorem}

\begin{theorem}[Polynomial ranks]\label{thm:curve}
Let $K$ have characteristic different from two. For every fixed $0<\alpha<1$, as $n\to\infty$,
\[
 \Rig{H_n}{K}(N^\alpha)\ge N^{1+\sqrt{1-\alpha^2}-O(1/\sqrt n)}.
\]
More generally, suppose that changing at most $N^{1+\beta}$ entries leaves rank at most $N^\alpha$, where $0\le\alpha,\beta\le1$ and $n\ge1$. Then
\[
 \beta\ge\sqrt{1-\alpha^2}-\sqrt{8\sqrt2/n},
 \qquad
 \alpha\ge\sqrt{1-\beta^2}-\sqrt{8\sqrt2/n}.
\]
\end{theorem}

At $r=\sqrt N$, we raise the exponent in Tomar's bound~\cite[Corollary~5.13(b)]{tom26} from $3/2+o(1)$ to $1+\sqrt3/2-o(1)$. For fixed $0<\alpha<1$ the gain over $N^{2-\alpha+o(1)}$ is polynomial since $\sqrt{1-\alpha^2}>1-\alpha$.

\begin{theorem}[The half-rank threshold]\label{thm:half-rank}
Let $K$ have characteristic different from two. For every fixed $0<\alpha<1/2$ there is a constant $c_\alpha>0$ such that for all sufficiently large $n$,
\begin{align*}
\Rig{H_n}{K}(\alpha N)&>N2^{c_\alpha\sqrt n}.
\end{align*}
For $n\ge2$, $\Rig{H_n}{K}(N/2)\le 2N$, and for even $n$ the upper bound is $N$.
\end{theorem}

For even $n$, equal eigenspace dimensions let us halve the rank by subtracting $2^{n/2}I$ (\cref{sec:symmetry}). For $n\ge3$, reaching rank at most $N/4$ takes more than $2^{\sqrt n/1024}$ changes per row on average (\cref{prop:finite}).

All three lower bounds extend to tables $(\chi(g))_{\chi,g}$ of finite abelian groups $G$, with $\chi:G\to K\setminus\{0\}$ satisfying $\chi(x+y)=\chi(x)\chi(y)$. We require $|G|$ invertible in $K$ and a primitive $e$th root of unity in $K$ for the least common multiple $e$ of the element orders (\cref{sec:midpoint,sec:symmetry}). We use OpenAI's method~\cite[Section~2]{ope26b} and, near half rank, Fourier symmetries.

Following Alman and Liang~\cite[Definition~3.2]{al25}, we call a matrix family \emph{Razborov rigid} over a fixed finite field if its rigidity is $\Omega(N^2)$ at some rank $r(n)$ exceeding $2^{(\log n)^c}$ for every fixed $c>0$ and all sufficiently large $n$.

\begin{corollary}\label{cor:ip}
$\IP\in\PSPACEcc\setminus\PHcc$. In particular, $\PHcc\subsetneq\PSPACEcc$.
\end{corollary}
\begin{proof}
By Razborov's criterion~\cite[Corollary~1]{raz89} (see~\cite[ECCC version, Theorem~6.16]{wun12}), it suffices that the $0/1$ matrices $B_n$ of $\IP_n$ are Razborov rigid over $\F_3$. Here is the argument.

For a depth-$h$ formula with $S$ nodes, take $t=9+\lceil\log_3 S\rceil$. Following Razborov and Smolensky~\cite{raz87,smo87}, replace each OR on bits $v$ by $1-\prod_{j=1}^t(1-(u_j\cdot v)^2)$ for independent uniform vectors $u_j$ over $\F_3$. This is exact at zero. Otherwise the dot products are uniform, so all vanish with probability $3^{-t}$. For AND complement inputs and output. On each input pair, correctness at every gate on its true inputs implies correctness of the composition. By a union bound and averaging, some choice errs on at most $S3^{-t}N^2\le3^{-9}N^2<N^2/512$ entries.

Write complemented leaves as $1-z$. The degree is at most $(2t)^h$, giving at most $(S+1)^{(2t)^h}$ monomials by padding products with ones. Each indicates an intersection of rectangles and has rank at most one. For $\PHcc$, constant $h$ and quasipolynomial $S$ therefore give quasipolynomial rank.

Over $\F_3$ we have $H_n=J+B_n$, where $J$ is the all-ones matrix. Adding $J$ preserves all error positions and raises rank by at most one. Thus \cref{thm:rigidity} gives $\Rig{B_n}{\F_3}(2^{\sqrt n}-1)>N^2/512$ for $n\ge100$. This rank threshold eventually exceeds every quasipolynomial in $n$, so $\IP\notin\PHcc$.

A balanced XOR tree on the rectangle tests $x_i y_i$ expands to a polynomial-size AND/OR formula of depth $O(\log n)$ with negations at the leaves. Thus $\IP\in\PSPACEcc$~\cite[p.~346]{bfs86}.
\end{proof}

Alman and Chen~\cite{ac19} used an NP oracle to construct Razborov-rigid matrices at infinitely many sizes. Bhangale et al.~\cite{bhpt20} improved the parameters nondeterministically. Chen, Lyu and Williams~\cite[Theorem~1.5]{clw20} reached rank $2^{n^{1-\eta}}$ for fixed $0<\eta<1$ and all large $n$ in polynomial time in $N$ with an NP oracle. This rank exceeds $2^{\sqrt n}$ for $\eta<1/2$.

At the same rank with an NP oracle, Chen and Lyu~\cite[Theorem~1.5]{cl21} attained $1/2-o(1)$ error over $\F_2$. Huang and Viola~\cite{hv21} also approach half error with such an oracle. Walsh entries take $O(\log N)$ deterministic time.

\subsection{Why sparsity helps even at full rank}\label{sec:overview}

Write $H_n=A+E$, where $\rank A\le 2^{\sqrt n}$. The support $\supp E$ is the set of changed entries. Even a permutation matrix has full rank, so knowing that $E$ is sparse need not save anything in rank.

OpenAI~\cite[Section~2]{ope26b} gives a numerical test interpolating between log rank and log support size. For a rectangle of height $L\ge0$ and width $W\ge0$, it assigns $M$ a \emph{price} $P_M(L,W)$. For the separation we treat the price as a black box with the following rules (\cref{thm:spectral}, \eqref{eq:exact-add} and \cref{lem:segments}).

For $M\ne0$ the axis values and universal bound are
\begin{align*}
 P_M(0,W)&=W\log\rank M,\qquad P_M(L,0)=L\log|\supp M|,\\
 P_M(L,W)&\le P_{H_n}(L,W)=n(L+\sqrt{L^2+W^2}).
\end{align*}
Put $P_0=-\infty$. For fixed $M$, convexity and homogeneity give $P_M(L+\ell,W+w)\le P_M(L,W)+P_M(\ell,w)$. Thus $A$ and $E$ may split the dimensions differently. At fixed dimensions, adding \emph{matrices} obeys a different rule. For $q\ge L+W>0$ write $D_M=(P_{H_n}-P_M)/q$ for the normalized deficit at this rectangle. Then \eqref{eq:exact-add} gives
\[
 1\le 2^{-D_A}+2^{-D_E},\qquad\text{so}\qquad P_{H_n}(L,W)\le\max\{P_A(L,W),P_E(L,W)\}+L+W.
\]
The second inequality takes $q=L+W$ and bounds the sum by twice its larger term. We must lower \emph{both} prices on the same rectangle.

\paragraph{The separation with one split.}
Suppose $|\supp E|\le 2^{-9}N^2$. Splitting $(1,w)=(1,0)+(0,w)$ gives
\[
 P_A(1,w)\le 2n+w\sqrt n,\qquad P_E(1,w)\le 2n-9+nw.
\]
For $w\asymp1/\sqrt n$ the rank penalty stays bounded but $nw$ consumes the support saving. Change only the split for $E$ to $(1,w)=(1/3,0)+(2/3,w)$. Apply the support identity to the first piece and the universal bound to the second. Since $\sqrt{1+t}\le1+t/2$,
\[
 P_E(1,w)\le \tfrac13(2n-9)+\tfrac{2n}3(1+\sqrt{1+9w^2/4})
 \le 2n-3+\tfrac34nw^2 .
\]
This retains a third of the saving and replaces the linear penalty by a quadratic one.

Take $w=11/(4\sqrt n)$. The two upper bounds are $2n+11/4$ and $2n+171/64$. Adding costs at most $1+w$, so
\[
 P_{H_n}(1,w)\le 2n+15/4+o(1),\qquad
 P_{H_n}(1,w)=2n+\frac{nw^2}{1+\sqrt{1+w^2}}=2n+121/32+o(1).
\]
Since $15/4=120/32<121/32$, this proves \cref{thm:rigidity} for sufficiently large $n$, enough for \cref{cor:ip}. For the explicit cutoff $n\ge100$, \cref{lem:arc} balances the two estimates in \cref{lem:segments} and \cref{thm:character} checks the constants.

\paragraph{Why vary both lengths?}
OpenAI's rank estimate permits a variable width split, with the support estimate taken on the axes. We vary both lengths, splitting off width $W-u$ for $A$ and height $L-v$ for $E$.\footnote{For $L,W>0$, the Lean formalization accompanying~\cite[Section~2]{ope26b} gives \eqref{eq:rank} for variable $u$ and \eqref{eq:sparse} for $v=0$ (\texttt{Geometry.lean}, \citelines{https://github.com/openai/math/blob/0a7d702ba75db81ba09de7600adeefcd637588c1/lean/OAI/LinearAlgebra/FiniteFourier/Geometry.lean}{127}{163}).} Suppose $\rank A\le N^\alpha$, $|\supp E|\le N^{1+\beta}$ and $\alpha^2+\beta^2<1$ with $\alpha,\beta\ge0$. Put
\[
 U=(\sqrt{1-\alpha^2},\alpha),\qquad V=(\beta,\sqrt{1-\beta^2}).
\]
For a unit vector $Z=(L,W)$ between them, \cref{lem:arc} gives $P_A\le n(L+Z\cdot U)$ and $P_E\le n(L+Z\cdot V)$ by aligning $(L,u)$ with $U$ and $(v,W)$ with $V$. The bisector equalizes the projections. The gap between $n(L+1)$ and either upper bound is at least $n\norm{U-V}^2/8$ (\cref{lem:arc}). It cannot exceed $L+W\le\sqrt2$, so even the first coordinates differ by only $O(1/\sqrt n)$. This gives \cref{thm:curve}.

\paragraph{Comparison at polynomial ranks.}
Let $1\le r\le N/2$. If $r$ is a power of two, Midrijanis~\cite[Theorem~1]{mid05} partitions $H_n$ into invertible Walsh blocks of order $2r$, up to sign. Each requires at least $r$ changes, giving $N^2/(4r)$ in every characteristic other than two. Rounding $r$ up to a power of two preserves the order $N^2/r$. For real Hadamard matrices Kashin and Razborov~\cite{kr98} proved $\Omega(N^2/r)$ and de Wolf~\cite[Theorem~2]{dew06} obtained $N^2/(4r)$.

The benchmark $(N^2/r)\log(N/r)$ comes from other families~\cite[pp.~49--50]{tom26}, including Friedman's code matrices over fixed finite fields~\cite[Theorem~1]{fri93} and Cauchy matrices over fields of size at least $2N$~\cite[Theorem~3.1]{sss97}.

OpenAI~\cite[Theorem~1.2 and p.~3]{ope26b} gives a Walsh rigidity bound of $\gamma N2^{\sqrt n/8}$ for all $r\le cN$, with absolute $0<c<1$ and $\gamma>0$. For $1\le r\le cN$, let $b$ be the smallest power of two with $cb\ge r$. Applying the bound to each of the $(N/b)^2$ Walsh blocks of order $b$ gives $\Omega((N^2/r)2^{\sqrt{\log r}/8})$ since $b=\Theta(r)$. Tomar~\cite[Corollary~5.13(b)]{tom26} proves this for more general Kronecker products using the planar price assignment of OpenAI~\cite[Theorem~1.2]{ope26a}. Inside a block, $\log b-\log r=O(1)$. Using the full matrix retains the gap $(1-\alpha)n$.

At $r=N^\alpha$ the block bound exceeds the logarithmic benchmark, though both have exponent $2-\alpha+o(1)$. \Cref{sec:midpoint} compares varying the rank segment alone ($v=0$), the support segment alone ($u=0$), or both in \cref{lem:segments}. The limiting exponents satisfy
\[
 2-\alpha < 1+\max\left\{
 \underbrace{\sqrt{\frac{1-\alpha}{1+\alpha}}}_{v=0},\
 \underbrace{\frac{1-\alpha^2}{1+\alpha^2}}_{u=0}
 \right\} < \underbrace{1+\sqrt{1-\alpha^2}}_{\text{both splits}} .
\]

\subsection{The least rank at a given error fraction}

Over $\F_3$, Alman and Liang~\cite{al25} proved rigidity $(1/2-o(1))N^2$ at $r=\alpha n$ for some $\alpha>0$. At $r=n^2/80$, Alman~\cite[Theorem~1]{alm26} proved a lower bound of $N^2/100$ for $n\ge2000$, and a Zenodo preprint of Maksov~\cite{mak26} raised the fraction to $13/100$.

Alman's argument~\cite[Sections~2--3]{alm26} distinguishes signed sums of $O(n)$ columns. If $\rank A\le r$, its columns give at most $3^r$ distinct sums. With only $2^{O(n^2)}$ choices of columns and signs, this count cannot force $r$ above order $n^2$. \Cref{thm:rigidity} reaches $r=2^{\sqrt n}$ at a smaller error fraction.

Let $r_\varepsilon(n)$ be the least rank over $\F_3$ attainable by changing at most $\varepsilon N^2$ entries of $H_n$. We obtain $r_{0.13}(n)=2^{\Theta(\sqrt n)}$.

\begin{theorem}[Rank versus error]\label{thm:tight}
Fix $0<\varepsilon_0<1/2$. Uniformly for $0<\varepsilon\le\varepsilon_0$ as $n\to\infty$,
\begin{align*}
\log r_\varepsilon(n)&=\Theta_{\varepsilon_0}\!\left(\min\left\{n,\sqrt{n\log(1/\varepsilon)}\right\}\right).
\end{align*}
\end{theorem}

Every fixed error in $(0,1/2)$ gives exponent $\Theta(\sqrt n)$. It drops to $o(\sqrt n)$ precisely when the error approaches $1/2$ from below (\cref{cor:half}). At $1/2$ a constant sign matrix suffices.

Alman and Williams~\cite[Theorem~1.5]{aw17} showed that $r_\varepsilon(n)$ equals the \emph{probabilistic rank}, the least $r$ for which a random matrix of rank at most $r$ errs with probability at most $\varepsilon$ at each entry. Translating $(x,y)$ by uniform $(a,b)$ and multiplying by $(-1)^{a\cdot y+b\cdot x+a\cdot b}$ spreads the errors uniformly.

In the probabilistic-rank formulation of $\mathrm{BP}\cdot\mathrm{MOD}_3\mathrm P$~\cite[Proposition~1]{aw17}, $\IP$ has cost $\Theta_\varepsilon(\sqrt n)$ for fixed $0<\varepsilon<1/2$. A random sum of $t$ products $f_i(x)g_i(y)$ over $\F_3$ must equal the bit $\IP_n(x,y)$ as a residue with probability at least $1-\varepsilon$ on each input. The minimum $t$ is the probabilistic rank of $B_n$ by rank factorization. By definition the cost is the index length $\lceil\log t\rceil$. The affine conversion between $B_n$ and $H_n$ changes each sample's rank by at most one either way.

For the lower bound at fixed $0<\varepsilon_0<1/2$, replace zeros by ones and take a majority of independent, sign-corrected translates. A constant number depending on $\varepsilon_0$ brings the error below $1/512$ at polynomial cost in rank (\cref{sec:tightness}), so \cref{thm:rigidity} applies. For $\varepsilon\le1/512$, \cref{thm:character} rules out rank $2^{a\sqrt n}$ whenever $1\le a\le\sqrt n/10$ and $2^{-9a^2}\ge\varepsilon$. Take the largest such $a$.

For the upper bound, Alman and Williams~\cite[Theorem~1.2]{aw17} count all monomials up to degree $O_\varepsilon(\sqrt n)$, giving $\log r_\varepsilon(n)=O_\varepsilon(\sqrt n\log n)$. Each monomial in $x_i y_i$ separates as $f(x)g(y)$ and has rank at most one. A tree removes the logarithm. Its carries use characteristic three. We do not claim the bound requires it. Put the bits $x_i y_i$ at the leaves of a complete tree of height $h$ with $81$ children per node, padding with zeros so $81^h<81n$. Each node sums its children and rounds one third of the sum to the nearest integer of the same parity as the sum.

For uniform independent $x,y$, summing $81$ independent children increases the maximum standard deviation by at most a factor of nine. Dividing by three leaves a factor of three plus bounded rounding error. The root preserves parity and has standard deviation $O(3^h)$. It suffices to fit the sign $(-1)^v$ on $O_\varepsilon(3^h)$ consecutive likely root values $v$.

The sign differs at $v$ and $v+3$, which coincide in $\F_3$. To distinguish them, count $j$-element subsets by $B_j(v)=\binom vj\bmod 3$, reducing only after counting. On any $k$ consecutive nonnegative integers the first $k$ such functions have an invertible evaluation matrix (\cref{sec:tightness}). For instance $B_3(0)\ne B_3(3)$. If a node rounds a sum $U=3q+a$ with $0\le a<3$, it stores $Y=q+\mathbf 1_{\{a=1\}}$. Modulo three, $(1+X)^U=(1+X^3)^q(1+X)^a$, so $B_{3k+b}(U)=B_k(q)B_b(a)$ for $0\le b<3$. The correction $B_1(U)+B_2(U)$ takes values $0,1,0$ at residues $0,1,2$. For general $j\ge1$, Pascal's identity adds the correction times $B_{j-1}(q)$ to $B_j(q)$. Comparing coefficients now gives $B_j(Y)=B_{3j}(U)+B_{3j-2}(U)+B_{3j-1}(U)$ (\cref{sec:tightness}, \eqref{eq:recurrence}).

To expand $B_\ell(U)$, group the $\ell$ chosen objects by child. If child $i$ contributes $a_i$ objects from its value $v_i$, the term is $\prod_i B_{a_i}(v_i)$. Since $\sum_i a_i=\ell\le3j$, there are at most $81^\ell$ choices. At each level the total index over all children is at most three times the previous total. Starting at $j=O_\varepsilon(3^h)$, the logarithm of the term count grows by at most $O(j)$ at the first level, $O(3j)$ at the next, and so on. The sum is $O(3^hj)=O_\varepsilon(9^h)=O_\varepsilon(\sqrt n)$. For error $2^{-d}$ the root interval grows by a factor $O(\sqrt d)$, giving degree and log monomial count $O(\sqrt{nd})$ (\cref{lem:parity}).

\subsection{Rigidity below half rank}

Write the rank threshold as $r=N2^{-d}$. At $d=1$, \cref{thm:half-rank} gives a linear edit budget. For $d\ge2$ we determine the order of the exponent over $\F_3$.

\begin{theorem}[Changes below half rank]\label{thm:high}
Let $n\ge3$ and $2\le d\le n$. Over every field $K$ of characteristic different from two,
\[
 \log\frac{\Rig{H_n}{K}(N2^{-d})}{N}
 \ge \max\left\{\frac{\sqrt{nd}}{2048},\ \sqrt{d(2n-d)}-\sqrt{8\sqrt2\,n}\right\}.
\]
In particular, for $d\to\infty$ the number of changes is at least $N2^{(1-o(1))\sqrt{d(2n-d)}}$.
Over $\F_3$ one can reach rank at most $N2^{-d}$ with at most $2^{C\sqrt{nd}}$ changes in each row and each column for an absolute constant $C$.
\end{theorem}

For $d\to\infty$ with $d=o(n)$, taking $\alpha=1-d/n$ in \cref{thm:curve} gives exponent $(1-o(1))\sqrt{2nd}$ above $N$. The block estimate gives only $d+\sqrt{n-d}/8-O(1)=o(\sqrt{nd})$. For bounded $d$ the subtraction in the second term can erase the entire gain. This is where the fixed-fraction estimates enter.

Over $\F_3$ this gives $N2^{\Theta(\sqrt{nd})}$ edits throughout $2\le d\le n$. At fixed $0<\alpha<1/2$, use \cref{thm:half-rank} and take $d=\max\{2,\log(1/\alpha)\}$ for the upper bound. Thus the cost is $N2^{\Theta_\alpha(\sqrt n)}=N^{1+o(1)}$.

With $N^\eta$ changes per row and column for fixed $0<\eta<1/10$, the least rank over $\F_3$ is $N^{1-\Theta(\eta^2)}$. Indeed \cref{thm:curve} gives $N^{\sqrt{1-\eta^2}-O(1/\sqrt n)}$ even for $N^{1+\eta}$ changes anywhere. For the other direction take $d=\eta^2 n/C^2$ in \cref{thm:high}.

\paragraph{When the rank is a fixed fraction of $N$.}
Even at only $N$ edits, rank $N/4$ gives $\alpha=1-2/n$, $\beta=0$. The bisector deficit $n(1-\norm{U+V}/2)=n(1-\sqrt{1-1/n})$ tends to $1/2$, less than the allowance $L+W\ge1$. Instead we make $D_A$ bounded away from zero and $D_E$ large enough that $2^{-D_A}+2^{-D_E}<1$.

Move the errors in exceptionally dense rows and columns into $A$, paying at most one in rank per removed row or column. Write $r=\rank A$ after this step. For Walsh, either $g:e_x\mapsto e_{x+a}$ or $g:e_x\mapsto(-1)^{a\cdot x}e_x$ is a symmetry with $H_ng=hH_n$ for an output sign change or permutation $h$. Hence
\[
 Ag-hA=hE-Eg .
\]
The left side has rank at most $2r$, the right side has sparse columns, and on $\ker A$ both act as $Ag$. If $Ag(\ker A)=\operatorname{im}A$, a column basis of this difference gives at most $2r$ sparse vectors whose span contains $\operatorname{im}A$.

For $0<r/N\le1/2-\delta$ with fixed $\delta>0$, we take a linear combination $T$ of $O(\log N)$ symmetries with $AT(\ker A)=\operatorname{im}A$. The subspace average of Vrana and Zuiddam~\cite[Lemma~3.6]{vz26} lets each new term close a constant fraction of the dimension gap (\cref{lem:lift}). Combining the corresponding output maps into $S$ leaves a difference $AT-SA$ of rank at most $2r$.

Collect the sparse vectors in $X$ and repeat for the transpose to get $Y$. Their columns span spaces containing the columns and rows of $A$, respectively. Hence $A=XRY^\top$ for some $R$, so $A_{ij}=\sum_{a,b}X_{ia}R_{ab}Y_{jb}$. If each column of $X,Y$ has at most $B$ nonzeros, \cref{lem:triangles} gives, at height $w$, width one and $Q=w+\sqrt{1+w^2}$,
\[
 P_A\le Q\log(2r)+2w\log B,\qquad P_{H_n}=Q\log N.
\]
The indices $a,b$ each have at most $2r$ choices. Once fixed, $i,j$ have at most $B$ choices each for a nonzero term. This second cost is weighted by the short side $w$.

Take $q=Q$ and $w=C/\sqrt n$. If $\log B\le c\sqrt n$, then $D_A\ge\log(N/(2r))-2Cc$, positive by a fixed amount for small $c$. If also $|\supp E|\le N2^{c\sqrt n}$, the axis split gives $P_E\le n(1+w)+Cc$, hence $D_E\ge C^2/2-Cc+o(1)$. Taking $C$ large and then $c$ small contradicts the sum rule. \Cref{thm:fixed-table} accounts for the removed rows and columns. \Cref{lem:cover} trades more vectors for smaller supports at $N/8$ and $N/4$.

\paragraph{Upper bounds.}
Alman and Williams~\cite[Theorem~1.1]{aw17} state that $N^\eta$ edits per row suffice to reach rank at most $N^{1-\Omega(\eta^2/\log(1/\eta))}$ over every field for small fixed $\eta>0$. Substituting $t\asymp\eta/\log(1/\eta)$ directly in their estimates on p.~10, $N^{O(t\log(1/t))}$ edits and rank $N^{1-\Omega(t^2)}$, gives a squared logarithm in the denominator. We compare with the stated bound.

Alman~\cite[Theorem~1.8]{alm21} and Kivva~\cite[Theorems~1.3 and~1.4]{kiv21} give non-rigidity bounds for more general Kronecker products over arbitrary fields.

OpenAI~\cite[p.~4]{ope26b} predicts a product of signs in a common eigenbasis of commuting operators and corrects the exceptional cases to obtain an exact circuit. In \cref{sec:high} we allow a low-rank remainder and control the support of the predictor over $\F_3$. For even $n$, each factor of $H_n=H_2^{\otimes n/2}$ has two equal-dimensional eigenspaces for $\pm2$. Their tensor products give equal-dimensional subspaces indexed by $z\in\{0,1\}^{n/2}$, where $z_i$ indicates a minus sign. On each subspace $H_n$ acts by $2^{n/2}(-1)^{\sum_i z_i}$. Let $g$ be the polynomial of \cref{lem:parity} for uniform bits and error $2^{-d}$. Let the \emph{error matrix} $E$ act by $2^{n/2}g(z)$ on the same subspace. Then $H_n-E$ is nonzero on at most a $2^{-d}$ fraction of the subspaces, so its rank is at most $N2^{-d}$. A degree-$j$ monomial acts by the minus projection on $j$ factors and by the identity elsewhere. Thus row and column indices of a nonzero entry agree outside those $j$ pairs, so $s$ monomials of degree at most $D$ cost at most $s4^D=2^{O(\sqrt{nd})}$ entries per row and column.

\section{Two segments in one rectangle}\label{sec:prices}

Write $m=\log N$. The two scalar bounds in \cref{lem:segments} suffice for the balancing argument in \cref{sec:midpoint}. We also give constructions that explain the lengths in the bounds.

\subsection{Geometric input}
We use the Euclidean tensor prices of OpenAI~\cite[Section~2]{ope26b}, based on~\cite{ope26a}. Work over an algebraically closed field $k$. At the four corners $A,B_0,A',B'_0$ of a rectangle of height $L$ and width $W$, in reading order, place the four indices of
\[
 T_M=\sum_{i,j}M_{ij}\,e_i\otimes e_j\otimes e_i\otimes e_j.
\]
This single array has entry $M_{ij}$ at $(i,j,i,j)$ and zero elsewhere. Write $P_M(L,W)$ for its price, with $P_0=-\infty$. At coincident sites group indices by taking tensor products. For example, at width zero the top corners merge, with basis $e_i\otimes e_j$ indexed by pairs. A local linear map acts independently at each site and may be scalar-valued. A wire between two sites is a common label, the sum of $e_i\otimes e_i$ over its possible values. A common label on several sites similarly supplies the same basis index at each. Tensor products group the factors at each site. Direct sums put the summands in separate blocks at every site, with mixed blocks zero. The unit is the scalar $1$ with a one-dimensional space per site.

\begin{theorem}[OpenAI~{\cite[Theorems~2.1 and~2.2]{ope26b}}]\label{thm:spectral}
One assignment of prices works simultaneously for all tensors and finite sets of sites in the Euclidean plane. For sites $S$ of positive diameter the price is $\delta(S)\log\Phi_S$, where $\delta(S)$ is half the perimeter of their convex hull and $\Phi_S$ assigns a nonnegative real number to each tensor on $S$, taking zero to zero and the unit to one. This \emph{spectral point} $\Phi_S$ is additive on direct sums, multiplicative on tensor products and cannot increase under local linear maps. The price at one site is zero for a nonzero tensor.
\begin{enumerate}
\item Prices are convex and positively homogeneous in the positions. Adding an unused site preserves the price. A common label with $q$ values costs $\log q$ times the half-perimeter of the convex hull of its sites, taken to be the length for a segment and zero for a point.
\item If a $q$-valued label agrees at $X,Y$ throughout the support, the map appending $e_a$ at $Z$ to each term with common label $a$ increases the price by at most
$\tfrac12(|X-Z|+|Y-Z|-|X-Y|)\log q$.
\item At fixed corners with $L+W>0$, $2^{P_M(L,W)/(L+W)}$ is subadditive in $M$.
\item For any $N\times N$ matrix the price is at most $m(L+\sqrt{L^2+W^2})$. For a full character table $F$ of a finite abelian group of order $N$ invertible in $k$,
\[
 P_F(L,W)=m\big(L+\sqrt{L^2+W^2}\big).
\]
\end{enumerate}
\end{theorem}

The normalization and parts~1 and~2 are Theorem~2.1(1)--(4) of~\cite{ope26b}. Part~3 is (2.2) there and part~4 is Theorem~2.2. The axis identities are (2.3). For the separation we need convexity and homogeneity, the axis identities, and parts~3 and~4. Only the direct construction below uses the copying rule in part~2.

At height zero the two sites carry the matrix $M$ in duplicated bases. At width zero they carry a diagonal matrix with diagonal $(M_{ij})_{i,j}$. Invertible row and column operations turn either into a wire of dimension equal to its rank, giving the two axis values in \cref{sec:overview}.

An ordinary sum of tensors on the same sites is a local image of a direct sum, by folding the two copies at each site. Thus $\Phi_S$ is subadditive, giving part~3 since $\delta(S)=L+W$. For $M=A+E$ and $q\ge L+W>0$, raising the subadditivity inequality to the power $(L+W)/q\le1$ gives
\begin{align}
 2^{P_M(L,W)/q}&\le 2^{P_A(L,W)/q}+2^{P_E(L,W)/q}. \label{eq:exact-add}
\end{align}
For $q=L+W$, bounding the sum by twice its larger term gives $P_M\le\max(P_A,P_E)+L+W$. We use the full sum in \cref{sec:symmetry}.

\subsection{Choosing how far to send each index}

\begin{lemma}\label{lem:segments}
For a nonzero $N\times N$ matrix $M$ put $r=\rank M$, $s=|\supp M|$. For $0\le u\le W$ and $0\le v\le L$,
\begin{align}
 P_M(L,W)&\le m\big(L+\sqrt{L^2+u^2}\big)+(W-u)\log r,\label{eq:rank}\\
 P_M(L,W)&\le m\big(L+\sqrt{v^2+W^2}\big)+(L-v)\log(s/N).\label{eq:sparse}
\end{align}
\end{lemma}
\begin{proof}
Split $(L,W)=(L,u)+(0,W-u)$ and apply the universal bound and the rank identity to obtain \eqref{eq:rank}. For \eqref{eq:sparse} split $(L,W)=(v,W)+(L-v,0)$. This gives $m(v+\sqrt{v^2+W^2})+(L-v)\log s$, as claimed.
\end{proof}

\paragraph{The two constructions.}
The highlighted segment carries the rank index on the left and a supported pair on the right.

\begin{center}
\begin{tikzpicture}[x=1cm,y=1cm,thick,font=\small]
\foreach \i in {0,1}{
\begin{scope}[xshift=\i*7cm]
\coordinate (A) at (-2,1); \coordinate (B) at (2,1);
\coordinate (C) at (-2,-1); \coordinate (D) at (2,-1);
\draw[black!25] (A)--(B)--(D)--(C)--cycle;
\ifnum\i=0
\coordinate (Q) at (-1.05,0); \coordinate (R) at (1.05,0);
\draw[ink] (Q)--(A)--(C)--cycle (R)--(B)--(D)--cycle;
\node at (0,-1.6) {Rank label};
\else
\coordinate (Q) at (0,.48); \coordinate (R) at (0,-.48);
\draw[ink] (Q)--(A)--(C)--(R) (Q)--(B)--(D)--(R);
\node at (0,-1.6) {Support label};
\fi
\draw[accent,very thick] (Q)--(R);
\foreach \p/\pos/\txt in {A/left/A,B/right/B_0,C/left/A',D/right/B'_0,Q/above/Q,R/below/R}{
\fill (\p) circle (1.6pt) node[\pos] {$\txt$};}
\end{scope}}
\end{tikzpicture}
\end{center}
For \eqref{eq:rank} put a horizontal segment $QR$ of length $W-u$ at the center. Send the rank index on $QR$. Supply $i$ on $A,A',Q$ and $j$ on $B_0,B'_0,R$. For $M=XY$ the common rank label is $1\le h\le r$. The functionals at $Q,R$ send basis pairs $(i,h),(j,h)$ to $X_{ih},Y_{hj}$, respectively. Summing over $h$ leaves coefficient $M_{ij}$ at the corners. Each triangle has perimeter $L+\sqrt{L^2+u^2}$.

For \eqref{eq:sparse} use a centered vertical segment $QR$ of length $\ell=L-v$, with $Q$ above $R$. Send a supported pair on this segment at cost $\ell\log s$, multiplying by its entry at one end. Decode $i,j$ at both ends. Copy $i$ from $Q,R$ to $A$, then from $A,R$ to $A'$. The distance $|A-R|$ cancels between the two copying charges. The total is
\[
 \tfrac m2\big(|Q-A|+L+|A'-R|-\ell\big)
 =\tfrac m2\big(\sqrt{v^2+W^2}+L-\ell\big).
\]
Repeat on the right for $j$ and erase the auxiliary indices by all-ones functionals. Adding both charges gives \eqref{eq:sparse}. For $\ell=0$, \eqref{eq:rank} with $u=W$ gives the same bound directly. Coincident copies of a label at one site are supplied locally.

Taking $u=v=0$ gives
\begin{align}
 P_M(L,W)&\le \min\{2mL+W\log r,\ mW+L\log s\}. \label{eq:split}
\end{align}

OpenAI~\cite[proof of Lemma~3.1, pp.~11--12]{ope26b} uses a rank wire of fixed length in a projection argument. We choose both lengths and balance the bounds at a common aspect ratio in \cref{lem:arc}.

\section{Balancing rank and support}\label{sec:midpoint}

Let $G$ be a finite abelian group of order $N>1$ and exponent $e$ (the least common multiple of its element orders). Put $m=\log N$. Assume $N$ is invertible in $K$ and $K$ contains a primitive $e$th root of unity. Write $F=F_G=(\chi(g))_{\chi,g}$ for the character table. Passing to an algebraic closure $k$ preserves nonzero minors and entries, hence ranks and supports. By the structure theorem, $G$ is a product of cyclic groups. On a factor of order $b\mid e$ the generator has $b$ possible images, the $b$th roots of unity in $K$. This gives all $N$ characters even over $k$.

A nontrivial character sums to zero since some translation scales the sum by a factor different from one. Thus $\sum_g\chi(g)\psi(g)^{-1}$ is zero for $\chi\ne\psi$ and $N$ for $\chi=\psi$, proving invertibility.

\begin{theorem}[Character tables]\label{thm:character}
For $m\ge100$ and $1\le a\le\sqrt m/10$,
\begin{align}
 \Rig{F_G}{K}(2^{a\sqrt m})&>2^{-9a^2}N^2,\label{eq:low-rank}\\
 \Rig{F_G}{K}(2^{-9a^2}N)&>2^{a\sqrt m}N.\label{eq:high-rank}
\end{align}
\end{theorem}

\noindent\begin{minipage}[c]{.65\linewidth}
Both bounds follow from one comparison. For $F=A+E$, take $p,q\in[0,1]$ with
\[
 \rank A\le2^{mp},\qquad |\supp E|\le N2^{mq}.
\]
On the first-quadrant unit circle, the rank estimate will use the point $U$ at height $p$ and the support estimate the point $V$ with first coordinate $q$. When $p^2+q^2<1$, $U$ lies below $V$. We choose the rectangle dimensions along the bisector $Z$.
\end{minipage}\hfill
\begin{minipage}[c]{.33\linewidth}
\centering
\begin{tikzpicture}[scale=2.33,font=\small]
\draw[black!60,->] (0,0)--(1.22,0) node[right] {$L$};
\draw[black!60,->] (0,0)--(0,1.17) node[above] {$W$};
\draw[black!40] (1,0) arc (0:90:1);
\coordinate (U) at (16:1);
\coordinate (V) at (70:1);
\coordinate (Z) at (43:1);
\draw[ink,thick] (U)--(0,0)--(V);
\draw[ink,dashed] (U)--(0,.27564) node[left] {$p$};
\draw[ink,dashed] (V)--(.34202,0) node[below] {$q$};
\draw[accent,thick,->] (0,0)--(Z);
\fill[ink] (U) circle (.8pt) node[right] {$U$};
\fill[ink] (V) circle (.8pt) node[above] {$V$};
\node[accent,above right] at (Z) {$Z$};
\end{tikzpicture}
\end{minipage}

\begin{lemma}\label{lem:arc}
For $F=A+E$ and $p,q$ as above, suppose $p^2+q^2<1$. Put
\[
 U=(\sqrt{1-p^2},p),\quad V=(q,\sqrt{1-q^2}),\quad
 Z=(L,W)=\frac{U+V}{\norm{U+V}} .
\]
Then
\begin{equation}\label{eq:arc}
 \frac m8\norm{U-V}^2\ \le\ m\left(1-\frac{\norm{U+V}}2\right)\ \le\ L+W .
\end{equation}
\end{lemma}
\begin{proof}
Since $p,q<1$, full rank rules out $E=0$ and full support rules out $A=0$. Take $u=Lp/U_1$ and $v=Wq/V_2$. Both $u\le W$ and $v\le L$ reduce to $pq\le U_1V_2$, which follows from $p^2+q^2<1$. These choices minimize the bounds obtained with $\log\rank A\le mp$ and $\log(|\supp E|/N)\le mq$. Indeed, by Cauchy--Schwarz,
\begin{align*}
 \sqrt{L^2+u^2}+(W-u)p&\ge (L,u)\cdot U+(W-u)p=Z\cdot U,\\
 \sqrt{v^2+W^2}+(L-v)q&\ge (v,W)\cdot V+(L-v)q=Z\cdot V.
\end{align*}
Our choices attain equality by parallelism. Thus \eqref{eq:rank} and \eqref{eq:sparse} bound $P_A,P_E$ by $m(L+Z\cdot U)$ and $m(L+Z\cdot V)$, respectively. Both projections equal $\norm{U+V}/2$ since $U\cdot(U+V)=V\cdot(U+V)=\norm{U+V}^2/2$. Comparing with $P_F=m(L+1)$ costs at most $L+W$ by \eqref{eq:exact-add}, giving the right side of \eqref{eq:arc}. The left side follows from the parallelogram identity,
\[
 8\left(1-\frac{\norm{U+V}}2\right)=\norm{U-V}^2+(2-\norm{U+V})^2.\qedhere
\]
\end{proof}

\begin{proof}[Proof of \cref{thm:character}]
Write $x=a/\sqrt m\le1/10$. A violation of \eqref{eq:low-rank} gives $p=x$, $q=1-9x^2$, so $p^2+q^2-1=x^2(81x^2-17)<0$. For $e_1=(1,0)$,
\[
 \norm{V-e_1}=\sqrt{18}\,x,\qquad
 \norm{U-e_1}=x\sqrt{\frac{2}{1+\sqrt{1-x^2}}}\le1.01x .
\]
By the reverse triangle inequality, the left side of \eqref{eq:arc} is at least $(\sqrt{18}-1.01)^2a^2/8>1.30a^2$. But $U_1+V_1\ge\sqrt{0.99}+0.91>1.9$ and $V_2\le\norm{V-e_1}$, so
\[
 L+W\le1+\frac WL=1+\frac{x+V_2}{U_1+V_1}\le1+\frac{1+\sqrt{18}}{19}<1.28.
\]
This is impossible. A violation of \eqref{eq:high-rank} interchanges $p$ and $q$, reflecting the two vectors across the diagonal and exchanging their roles. Both sides of \eqref{eq:arc} are unchanged.
\end{proof}

\begin{proof}[Proof of \cref{thm:rigidity}]
For $G=\F_2^n$, the characters in characteristic different from two are precisely $y\mapsto(-1)^{x\cdot y}$. Thus $F_G=H_n$ and \eqref{eq:low-rank} with $a=1$ applies.
\end{proof}

\begin{proof}[Proof of \cref{thm:curve} for character tables]
Use $m=\log N$ in place of $n$. If $p^2+q^2\ge1$, then $q\ge\sqrt{1-p^2}$ and $p\ge\sqrt{1-q^2}$. Otherwise \cref{lem:arc} and $L+W\le\sqrt2$ give
\[
 \max\{\sqrt{1-p^2}-q,\ \sqrt{1-q^2}-p\}
 \le \norm{U-V}\le\sqrt{8\sqrt2/m}.
\]
Taking $p=\alpha$ and $q=\beta$ proves both finite inequalities.

For $0\le d\le m$, put $s=\Rig{F_G}{K}(N2^{-d})$. For a minimizing decomposition take $p=1-d/m$ and $q=m^{-1}\log(\max\{N,s\}/N)$. The first inequality gives
\begin{equation}\label{eq:curve}
 \log\frac{\max\{N,s\}}{N}\ge\sqrt{d(2m-d)}-\sqrt{8\sqrt2\,m}.
\end{equation}
For fixed $0<\alpha<1$ and $d=(1-\alpha)m$ the right side is $m\sqrt{1-\alpha^2}-\sqrt{8\sqrt2\,m}$, which is eventually positive. Thus $s>N$ and the asserted power of $N$ follows.
\end{proof}

\paragraph{What each split contributes.}
Fix $0<p<1$ and $0\le q<1$. We compare the two bounds in \cref{lem:segments} on one rectangle. Normalize $L^2+W^2=1$. Subtracting $mL$ and dividing by $m$ leaves target value $1$ and upper bounds
\[
 f(x)=\sqrt{1-2Wx+x^2}+px,\quad
 g(y)=\sqrt{1-2Ly+y^2}+qy,\qquad x=W-u,\quad y=L-v .
\]
To contradict \eqref{eq:exact-add} using these bounds, both must be strictly below $1$. Conversely, fixed strict savings suffice for large $m$ since $(L+W)/m\to0$.

By convexity and $f'(0)=p-W$, some $x\in[0,W]$ gives a strict saving exactly when $W>p$. Likewise $g$ admits a saving exactly when $L>q$. For $v=0$ we require $g(L)=W+Lq<1$, or $W<(1-q^2)/(1+q^2)$. Combining with $W>p$ gives $q<\sqrt{(1-p)/(1+p)}$. For $u=0$ the interval is $q<L<(1-p^2)/(1+p^2)$. With both splits a direction satisfying $W>p$ and $L>q$ exists exactly when $p^2+q^2<1$. Even $x=y>0$ sufficiently small then works.

Thus for each fixed $q$ below the corresponding threshold the edit count exceeds $N^{1+q}$ for large $m$. This gives the limiting exponents in \cref{sec:overview}.

At $m=n$, $p=1/\sqrt n$ and $q=1-9/n$, the choice $v=0$ would require $1/\sqrt n<W<(1-q^2)/(1+q^2)=O(1/n)$, impossible for large $n$. The support split in \cref{sec:overview} succeeds with $u=0$.

\paragraph{Other matrices.}
\Cref{thm:curve,thm:character} also hold for a Kronecker product of $m$ invertible $2\times2$ matrices with no zero entries, over any field. Over the algebraic closure choose the planar price assignment of Tomar~\cite[Theorem~2.4 and (2)]{tom26}. OpenAI's theorem on Euclidean spectral points~\cite[Theorem~1.2]{ope26a} provides compatible prices for all finite planar configurations, with wire costs proportional to Euclidean distance (Tomar's Hypothesis~F). The resulting prices obey the copying and sum rules with the same half-perimeter $L+W$. For this same assignment Tomar~\cite[Theorem~4.2]{tom26} gives the product price $m(L+\sqrt{L^2+W^2})$. Full rank and full support complete the argument as before.

For $G=\mathbb Z/N\mathbb Z$ over $\mathbb C$, the same choice $a=1$ gives a constant edit fraction for the discrete Fourier matrix at threshold $r=2^{\sqrt{\log N}}$. The non-rigidity results of Dvir and Liu for this matrix~\cite[Theorem~1.10]{dl19} and of Alman and Williams for $H_n$~\cite[Theorem~1.1]{aw17} allow far fewer edits at much larger target ranks.

\section{The rank needed at a given error}
\label{sec:tightness}

For \cref{thm:tight} we combine \cref{sec:midpoint} with a sparse polynomial for parity over $\F_3$. For fixed error, interpolating directly on the likely values of the sum of $m$ bits gives degree $O(\sqrt m)$, even for biased bits. But the binomial term of index $j$ on that sum contains all $\binom mj$ squarefree monomials of degree $j$. At $j=\Theta(\sqrt m)$ this is $2^{\Theta(\sqrt m\log m)}$. The tree below preserves the degree bound while reducing the count. We need both bounds in \cref{sec:high}.

\begin{lemma}[Sparse parity polynomial]\label{lem:parity}
There is an absolute constant $C_0\ge1$ with the following property. Let $z_1,\ldots,z_m$ be independent random bits with arbitrary means, let $0<\varepsilon\le1/2$, and put $s\coloneqq\log(1/\varepsilon)$. Some multilinear polynomial $g$ over $\F_3$, depending on the means, with at most $2^{C_0\sqrt{ms}}$ monomials, each of degree at most $C_0\sqrt{ms}$, satisfies
\begin{align*}
\Pr\bigl[g(z)\ne(-1)^{z_1+\cdots+z_m}\bigr]&\le\varepsilon.
\end{align*}
\end{lemma}
\begin{proof}
For $m=0$ take $g=1$. Assume $m\ge1$.

The construction shortens the range on which we must compute parity. At each node of a tree we add the integers stored at its children, divide the sum by three, and retain just enough of the remainder to preserve parity. If the sum is $U=3q+a$ with $0\le a<3$, the node stores its \emph{carry}
\begin{align}
Y&\coloneqq q+\mathbf 1_{\{a=1\}}.\label{eq:carry}
\end{align}
For example, the sums $6,7,8$ have carries $2,3,2$. In general $Y\equiv U\pmod 2$ and $\abs{Y-U/3}\le2/3$. These operations are on ordinary integers. We will represent functions of $Y$ over $\F_3$ without dividing by three in the field.

Why use $81$ children? We will interpolate parity near the mean of the root. With $b$ children, fluctuations grow by a factor $\sqrt b/3$ per level, up to a bounded rounding error. Expanding each interpolation term back toward the leaves costs a factor of three per level in the binomial index. Any fixed $b>9$ makes the rounding errors sum geometrically, and the two factors over $h$ levels multiply to $(\sqrt b/3)^h3^h=\sqrt{b^h}$. Choosing $b=81$ makes both factors three.

Pad the input bits with zeros to $81^h$ leaves, with $h$ minimal. Apply \eqref{eq:carry} up this complete tree. The root $Y_*$ has the parity of $z_1+\cdots+z_m$.

\emph{Concentration.} Say that a real random variable $X$ has subgaussian parameter $\sigma>0$ if
\begin{align*}
\E\exp\bigl(\lambda(X-\E X)\bigr)\le\exp(\lambda^2\sigma^2/2)
\qquad(\lambda\in\R).
\end{align*}
By Hoeffding's lemma a variable in an interval of length $b$ has parameter $b/2$. For sums of independent variables the squared parameters add. Without independence we can still add the parameters. Indeed, for centered $X,Y$ with parameters $\sigma,\tau$, the variable $(X+Y)/(\sigma+\tau)$ is a convex combination of $X/\sigma$ and $Y/\tau$. Both have parameter one, so their convex combination does too by convexity of $t\mapsto e^{\lambda t}$.

Each leaf has parameter $1/2$, whatever the mean of its bit. If the child variables have parameter $\sigma_{i-1}$, independence of disjoint subtrees gives $U/3$ parameter $\sqrt{81}\sigma_{i-1}/3=3\sigma_{i-1}$. The rounding error $Y-U/3$ lies in $[-2/3,2/3]$ and may depend on $U$. Hence we may take
\begin{align*}
\sigma_0=\tfrac12,\qquad
\sigma_i=3\sigma_{i-1}+\tfrac23,\qquad
\sigma_h=\tfrac56\cdot3^h-\tfrac13<3^h.
\end{align*}
Applying Markov's inequality to $\exp(\pm\lambda(Y_*-\E Y_*))$ with $\lambda=u/9^h$ gives
$\Pr(\abs{Y_*-\E Y_*}>u)\le2\exp(-u^2/(2\cdot 9^h))$ for $u>0$.
Take $u=2\cdot3^h\sqrt s$. Since $s\ge1$, the tail is at most $2e^{-2s}\le 2^{-s}=\varepsilon$. Thus the interval $I$ of nonnegative integers within $u$ of $\E Y_*$ has $\abs I=O(3^h\sqrt s)$ and contains $Y_*$ with probability at least $1-\varepsilon$.

\emph{Interpolation.} We use the binomial basis for consecutive weights as in Alman and Williams~\cite[Lemma~3.1]{aw15}. For a nonnegative integer $v$ put $B_j(v)\coloneqq\binom vj\bmod 3$, computing the binomial coefficient before reduction. The functions $B_j$ with $0\le j<\abs I$ span all $\F_3$-valued functions on $I$. To see this, induct on $\abs I$, starting with $B_0=1$ on a singleton. For any function $f$ on a longer interval, expand $f(v+1)-f(v)$ in the $B_j$ with $j<\abs I-1$ on $I$ minus its last point. By Pascal's identity $B_{j+1}(v+1)-B_{j+1}(v)=B_j(v)$, so shifting each index up by one gives a function with the same first differences as $f$. Adding a constant recovers $f$ on $I$. This works even when $I$ contains both $v$ and $v+3$, whose parities differ. Choose $c_j\in\F_3$ so that $\sum_{j<\abs I} c_j B_j(v)=(-1)^v$ on $I$.

\emph{Counting monomials.} We claim that at height $i$ the function $B_j(Y)$ can be represented on the input bits by a polynomial with at most $2^{K_i j}$ monomials, each of degree at most $3^ij$, where $K_i=O(3^i)$. At the leaves take $K_0=0$, since $B_0=1$, $B_1(z)=z$ and $B_j(z)=0$ for $j\ge2$. At every node $B_0=1$.

For the induction we use the first digit of Lucas's theorem. Compare coefficients in $\F_3[X]$ in
\begin{align*}
(1+X)^U&=(1+X)^a(1+X^3)^q.
\end{align*}
This gives $B_{3k+b}(U)=B_k(q)B_b(a)$ for $0\le b<3$. Since $\mathbf 1_{\{a=1\}}=B_1(a)+B_2(a)$ in $\F_3$, Pascal's identity and \eqref{eq:carry} give, for $j\ge1$,
\begin{align}
B_j(Y)&=B_j(q)+B_{j-1}(q)\bigl(B_1(a)+B_2(a)\bigr)\notag\\*
      &=B_{3j}(U)+B_{3j-2}(U)+B_{3j-1}(U).\label{eq:recurrence}
\end{align}
Writing $Y_1,\ldots,Y_{81}$ for the children, each term on the right expands as
\begin{align*}
B_\ell(U)&=\sum_{j_1+\cdots+j_{81}=\ell}\prod_{t=1}^{81} B_{j_t}(Y_t).
\end{align*}
There are at most $81^\ell$ tuples, by allocating $\ell$ labelled objects to the children. Thus the entire product for one tuple costs at most $2^{K_{i-1}\ell}$ monomials, each of degree at most $3^{i-1}\ell$. As $\ell\le3j$ in \eqref{eq:recurrence}, the degree is at most $3^ij$, and it suffices to take
\begin{align*}
K_i&=3K_{i-1}+3\log 81+\log 3=O(3^i).
\end{align*}
Replacing positive powers of each bit by the bit itself can only decrease the count and the degree.

The polynomial $g\coloneqq\sum_{j<\abs I} c_j B_j(Y_*)$ is correct whenever $Y_*\in I$. Since $81^h<81m$, we have $9^h<9\sqrt m$, and the number of monomials and the degree of $g$ are at most
\begin{align*}
\abs I\cdot 2^{K_h\abs I}&=2^{O(9^h\sqrt s)}=2^{O(\sqrt{ms})},\qquad
3^h\abs I=O(9^h\sqrt s)=O(\sqrt{ms}).
\end{align*}
\end{proof}

\begin{proof}[Proof of \cref{thm:tight}]
A symmetry of $H_n$ converts average error into pointwise error~\cite[Theorem~1.5]{aw17}. Given a matrix $A$, choose $u,v\in\F_2^n$ independently and uniformly and set
\begin{align}
A_{u,v}(x,y)&\coloneqq
(-1)^{x\cdot v+u\cdot y+u\cdot v} A(x+u,y+v).\label{eq:shift}
\end{align}
The sign factor splits into row and column scalings, so the rank is unchanged. Expanding $(x+u)\cdot(y+v)$ shows that this transformation fixes $H_n$. Hence at any given entry the error probability is exactly the fraction of errors of $A$. Conversely, some sample of a pointwise approximation has at most its expected fraction of errors. Thus $r_\varepsilon(n)$ equals the probabilistic rank at error $\varepsilon$.

\paragraph{Lower bound.}
Write $s=\log(1/\varepsilon)$ and suppose $n\ge100$. For $s\ge9$, take
\begin{align*}
a=\min\left\{\sqrt{s/9},\sqrt n/10\right\}
\end{align*}
in \eqref{eq:low-rank} with $G=\F_2^n$. Then $a\ge1$ and $\varepsilon\le 2^{-9a^2}$. Thus $\log r_\varepsilon(n)>a\sqrt n=\min\{\sqrt{ns/9},n/10\}$.

For $s<9$ it suffices to prove $\log r_\varepsilon(n)=\Omega_{\varepsilon_0}(\sqrt n)$. Suppose $A$ has rank $r$ and error fraction at most $\varepsilon$. We can fill its zeros with $1$ by applying $z\mapsto z+1-z^2$ entrywise. This preserves all correct entries and gives a sign matrix of rank at most $R=r+1+r^2$. Indeed, the entrywise product of matrices of ranks $r_1,r_2$ has rank at most $r_1r_2$, by multiplying their rank-one expansions.

Take the entrywise majority of $\kappa$ independent translates of this sign matrix corrected as in \eqref{eq:shift}. For an odd constant $\kappa=\kappa(\varepsilon_0)$ large enough, the probability of a wrong majority is below $1/512$ at each entry, by the binomial tail bound since each error probability is at most $\varepsilon_0<1/2$. Applying any $\F_3$-valued function of $\kappa$ signs entrywise to these matrices gives rank at most $(1+R)^\kappa$. Indeed, interpolation at $z_1=\pm1$ writes the function as $C+z_1D$ with $C,D$ depending only on the remaining signs. Starting from rank at most one for constants, each additional sign therefore multiplies the rank bound by at most $1+R$.

Fix the translates to attain at most the expected error. By \cref{thm:rigidity}, $(1+R)^\kappa>2^{\sqrt n}$ for $n\ge100$, giving $\log r=\Omega_{\varepsilon_0}(\sqrt n)$ as $n$ grows.

\paragraph{Upper bound.}
If $s\ge n$ use $H_n$ itself. Otherwise, for independent uniform $x,y\in\F_2^n$, the bits $z_i=x_iy_i$ are independent with mean $1/4$, and $H_n(x,y)=(-1)^{z_1+\cdots+z_n}$. \Cref{lem:parity} with $m=n$ gives a polynomial $g$ with at most $2^{C_0\sqrt{ns}}$ monomials such that
\begin{align*}
\Pr_{x,y}\bigl[g(x_1y_1,\ldots,x_ny_n)\ne H_n(x,y)\bigr]&\le\varepsilon.
\end{align*}
A monomial $\prod_{i\in S}x_iy_i$ is the product of $\prod_{i\in S}x_i$ and $\prod_{i\in S}y_i$, so as a matrix indexed by $(x,y)$ it has rank at most one. Hence the matrix $\bigl(g(x_1y_1,\ldots,x_ny_n)\bigr)_{x,y}$ differs from $H_n$ on at most $\varepsilon N^2$ entries and has rank at most $2^{C_0\sqrt{ns}}$, so $r_\varepsilon(n)\le2^{C_0\sqrt{ns}}$.
\end{proof}

The fixed gap from $1/2$ in \cref{thm:tight} is essential. When a small advantage over random guessing suffices, we can approximate parity on shorter blocks. Alman and Liang~\cite[Theorem~1.6]{al25} relate Boolean rigidity of a sign matrix to that of its tensor powers. We give a direct argument for blocks of possibly unequal sizes. Adding their approximations over $\F_3$ keeps the rank small, and a character of $\F_3$ turns the sum into a product.

\begin{corollary}\label{cor:half}
For every sequence $0<\varepsilon_n<1/2$,
\begin{align*}
    \log r_{\varepsilon_n}(n)=o(\sqrt n)
    \quad&\Longleftrightarrow\quad \varepsilon_n\longrightarrow 1/2.
\end{align*}
\end{corollary}
\begin{proof}
If $\varepsilon_n$ does not tend to $1/2$, then $\varepsilon_n\le\varepsilon_0$ along an infinite subsequence for some $\varepsilon_0<1/2$. On this subsequence \cref{thm:tight} gives $\log r_{\varepsilon_n}(n)=\Omega_{\varepsilon_0}(\sqrt n)$.

For the converse, split the $n$ coordinates into $k$ blocks of sizes differing by at most one, where $1\le k\le n$. Let $h_j$ be the parity sign of the bits $x_i y_i$ in block $j$, so $H_n=\prod_j h_j$. For uniform independent $x,y$, apply \cref{lem:parity} to each block with error $1/8$. As above, the resulting matrices $g_j$ have rank at most $2^{O(\sqrt{n/k})}$ over $\F_3$.

Put $\omega=e^{2\pi i/3}$. On a correct entry the imaginary part of $h_j\omega^{g_j}$ is $\sqrt3/2$, and on any other entry it is at least $-\sqrt3/2$. Hence $\abs{\E h_j\omega^{g_j}}\ge 3\sqrt3/8>1/2$. For $S=\sum_j g_j$ in $\F_3$, independence of the blocks gives
\begin{align*}
    \abs{\E H_n\omega^S}
    &=\prod_{j=1}^k\abs{\E h_j\omega^{g_j}}\ge 2^{-k}.
\end{align*}
Choose $f(a)\in\{1,-1\}$ to be the more frequent sign of $H_n$ among entries with $S=a$, breaking ties arbitrarily. Then
\begin{align*}
    \E[H_n f(S)]&=\sum_{a\in\F_3}\abs{\E[H_n\mathbf 1_{\{S=a\}}]}
    \ge\abs{\E H_n\omega^S}\ge 2^{-k}.
\end{align*}
Thus $f(S)$ agrees with $H_n$ on a fraction at least $1/2+2^{-k-1}$ of the entries. The sum $S$ has rank $R\le k\,2^{O(\sqrt{n/k})}$. Since $f$ is represented over $\F_3$ by a polynomial of degree at most two, applying it entrywise gives
\begin{align*}
    r_{1/2-2^{-k-1}}(n)&\le 1+R+R^2\le k^2\,2^{C\sqrt{n/k}}
\end{align*}
for an absolute constant $C$. If $\varepsilon_n\to1/2$, then for each fixed $k$ we eventually have $\varepsilon_n\ge1/2-2^{-k-1}$. By monotonicity,
$\limsup_{n\to\infty}\log r_{\varepsilon_n}(n)/\sqrt n\le C/\sqrt k$.
Letting $k$ tend to infinity proves the converse.
\end{proof}

\section{Sparse spanning vectors from Fourier symmetries}
\label{sec:symmetry}

Let $F=F_G$ be a character table as in \cref{thm:character}, now allowing any order $N>1$. Put $m=\log N$. We work over an algebraic closure $k$ of $K$. Suppose $F=A+E$, where $\rank A=r$. A basis of the column space of $A$ has only $r$ vectors, but each may have $N$ nonzero coordinates. We seek a small family of sparse vectors whose span contains $\operatorname{im}A$.

\subsection{The price of a sparse factorization}
\label{sec:triangle}

\begin{lemma}\label{lem:triangles}
Suppose $A=XCY^\top\ne0$, where $X,Y$ have at most $b$ columns each, with at most $D$ nonzeros per column. For $w>0$ write $Q=w+\sqrt{1+w^2}$. Then
\begin{align}
 P_A(w,1)&\le Q\log b+2w\log D. \label{eq:triangle}
\end{align}
\end{lemma}
\begin{proof}
Since $A\ne0$, we may round $b,D$ down to positive integers. Pad $X,Y,C$ with zeros so that $C$ is $b\times b$. Let $J_D$ be the $D\times D$ all-ones matrix. We obtain $T_A$ from $T_{C\otimes J_D}=T_C\otimes T_{J_D}$ by local maps at the four corners.

On the left, both corners see the same label $(a,t)$. If $i$ is the $t$-th nonzero position in column $a$ of $X$, send $e_{(a,t)}$ to $X_{ia}e_i$ at the top and to $e_i$ at the bottom. Send unused positions to zero. Do the same on the right with $Y$. The coefficient at $(i,j,i,j)$ is then $\sum_{a,b'}X_{ia}C_{a,b'}Y_{jb'}=A_{ij}$, and all other entries vanish.

Prices add on tensor products at the same sites. Since $J_D$ has rank one, the universal bound for $C$ and \eqref{eq:split} for $J_D$ give
\[
 P_A(w,1)\le P_C(w,1)+P_{J_D}(w,1)\le Q\log b+2w\log D.\qedhere
\]
\end{proof}

If the columns of $X$ and $Y$ span spaces containing the images of $A$ and $A^\top$, respectively, the required $C$ exists. Choose linear sections $L_X,L_Y$ of $X,Y$ on their images and extend them linearly to the ambient spaces. Then $C=L_X A L_Y^\top$ works.

For $F=A+E$, let $s>0$ bound $|\supp E|$ and again put $Q=w+\sqrt{1+w^2}$. Suppose $P_A(w,1)\le Q\log(\lambda N)+2w\log B$. The price of $F$ is $mQ$, while \eqref{eq:split} gives $P_E(w,1)\le m+w\log s$. Applying \eqref{eq:exact-add} with $q=Q$ and dividing by $2^m$ gives
\begin{align}
 1&\le \lambda\,2^{2w\log B/Q}
   +2^{(w\log(s/N)-m(\sqrt{1+w^2}-1))/Q}. \label{eq:test}
\end{align}
The first term can be omitted if $A=0$, and the second if $E=0$. For fixed $0<\lambda<1$, set $w=C/\sqrt m$. If $\log B,\log(s/N)\le c\sqrt m$, the right side is at most $\lambda 2^{2Cc}+2^{Cc-C^2/2+o(1)}$ as $m\to\infty$. Choosing $C$ large and then $c>0$ small makes this less than one.

\subsection{Translating a subspace}

A monomial matrix permutes the standard basis vectors and scales them by nonzero constants. Let $\mathcal G$ be the group generated on $k^G$ by
\begin{align*}
 e_x&\longmapsto e_{x+a}, & e_x&\longmapsto\psi(x)e_x
 \qquad(a\in G,\ \psi\in\widehat G).
\end{align*}
Both kinds of matrices are monomial. Their commutators are scalar roots of unity of bounded order, so $\mathcal G$ is finite. Each $g\in\mathcal G$ satisfies $Fg=h_gF$ for a monomial $h_g$, since translating a column index scales the rows and multiplying by a character permutes them.

Since $F$ is invertible, its rows form a basis of $k^G$. Hence the $\diag(\psi)$ span all diagonal matrices. A nonzero invariant subspace is stable under every coordinate projection, so it contains a coordinate vector and then all of them by translation. This proves irreducibility. The same argument applies to $F^\top$ by duality and to the independent actions on $k^{G^p}$ since the character table of $G^p$ is $F^{\otimes p}$.

We use the following averaging lemma of Vrana and Zuiddam~\cite[Lemma~3.6]{vz26}. We include their argument since it applies in arbitrary characteristic.

\begin{lemma}\label{lem:intersection}
Let a finite group act irreducibly on an $M$-dimensional vector space $V$, with $M>0$. For subspaces $U,W$ and a uniform group element $g$,
\begin{align}
 \E_g\dim(W\cap gU)&\le\frac{\dim W\dim U}{M}. \label{eq:intersection}
\end{align}
\end{lemma}
\begin{proof}
Fix $U$ and let $f(W)$ be the left side minus the right side. For every subspace $Z$,
$(W\cap Z)+(W'\cap Z)\subseteq(W+W')\cap Z$.
The intersection of the summands is $(W\cap W')\cap Z$. The dimension formula and averaging give
\begin{align*}
 f(W)+f(W')&\le f(W+W')+f(W\cap W').
\end{align*}
The function takes finitely many values and is invariant under the action. Choose a maximizer of largest dimension. Its sum with any translate is again a maximizer and hence equals it. Irreducibility makes it zero or $V$, and $f$ vanishes at both.
\end{proof}

\subsection{Spanning the entire image below half rank}
\label{sec:increase}

Suppose $E$ has at most $D$ nonzeros per row and column. On $\ker A$, the sparse matrix $Ag-h_gA=h_gE-Eg$ agrees with $Ag$. To make its image contain $\operatorname{im}A$, it suffices that $Ag(\ker A)=\operatorname{im}A$. The dimensions permit this when $r\le N/2$. A linear combination of a few group elements gives the required map for $r<N/2$.

\begin{lemma}\label{lem:lift}
If $0<r<N/2$ and $\rho=r/N$, there is a linear combination $T$ of at most $\ell=\lceil\ln N/(1-2\rho)\rceil$ elements of $\mathcal G$ such that
\begin{align}
 AT(\ker A)&=\operatorname{im} A. \label{eq:onto}
\end{align}
\end{lemma}
\begin{proof}
Start with $T=0$. Put $U=\ker A$ and suppose $B=AT|_U$ has rank $j<r$. Let $X=\ker B$ in $U$ and let $L$ be $A$ followed by the quotient modulo $\operatorname{im}B$. We have $\dim X=N-r-j$ and $\rank L=r-j$. Applying \cref{lem:intersection} to $X$ and $\ker L$, choose $g$ with
\begin{align*}
 h\coloneqq\rank(Lg|_X)
 &=\dim X-\dim(gX\cap\ker L)\\
 &\ge\frac{N-r-j}{N}(r-j)\ge(1-2\rho)(r-j).
\end{align*}

For some $t\in k$, replacing $T$ by $T+tg$ increases $j$ by at least $h$. Indeed, choose bases making $B$ an identity block of size $j$ with zeros elsewhere. The lower right block of $Ag|_U$ represents $Lg|_X$. Choose an invertible $h\times h$ minor there and adjoin the first $j$ rows and columns. In the resulting minor of $B+tAg|_U$ the coefficient of $t^h$ is the nonzero determinant of the chosen block. Each lower row forces a factor $t$, leaving the upper rows to use the identity. Since $k$ is infinite we can make the minor nonzero.

The deficit $r-j$ therefore contracts by a factor at most $2\rho$ per step. After $\ell$ steps it is at most $r\exp(-(1-2\rho)\ell)\le r/N<1$. This proves \eqref{eq:onto}.
\end{proof}

Set $S=FTF^{-1}$. Both $T$ and $S$ are sums of at most $\ell$ scalar multiples of monomial matrices. The identity
\begin{align}
 J=AT-SA&=SE-ET \label{eq:commute}
\end{align}
shows that $J$ has rank at most $2r$ and at most $2\ell D$ nonzeros per column. On $\ker A$ it agrees with $AT$, so \eqref{eq:onto} gives $\operatorname{im}A\subseteq\operatorname{im}J$. Select a basis from the columns of $J$ itself. Applying the same argument independently to $F^\top$ supplies the other list of spanning vectors. Thus \cref{lem:triangles} gives \eqref{eq:test} with $\lambda=2\rho$ and $B=2\ell D$. Neither $T$ nor $S$ has to be invertible.

\begin{theorem}\label{thm:fixed-table}
Let $F$ be a character table as in \cref{thm:character}, with the size condition replaced by $m=\log N\ge16x$, where $0<\varepsilon<1$ and $x=\log(4/\varepsilon)$. Then
\begin{align}
 \Rig{F}{K}\left(\frac{1-\varepsilon}{2}N\right)
 &>\frac{\varepsilon^2 N}{32m}\,
       2^{(\varepsilon/16)\sqrt{m/x}}. \label{eq:uniform}
\end{align}
\end{theorem}
\begin{proof}
Let $s$ be the right side of \eqref{eq:uniform}. Suppose $F=A_0+E_0$ with $\rank A_0\le(1-\varepsilon)N/2$ and $\abs{\supp E_0}\le s$. Set $D=8s/(N\varepsilon)$. Remove all entries of $E_0$ in rows or columns with more than $D$ nonzeros, leaving $E$. There are at most $s/D$ exceptional rows and at most $s/D$ exceptional columns. The removed entries form a matrix of rank at most $2s/D$, by separating those on the exceptional rows from the remaining ones. Moving them to $A=F-E$ gives $2\rho=2\rank A/N\le1-\varepsilon/2$.

We may take $\ell\le\lceil2\ln N/\varepsilon\rceil\le2m/\varepsilon$ since $m\ge32$. Hence $2\ell D\le B_*=32ms/(N\varepsilon^2)$. Take $w=2\sqrt{x/m}\le1/2$. By the choice of $s$ we have $2w\log B_*=\varepsilon/4$. The first term in \eqref{eq:test} is at most
\begin{align*}
 (1-\varepsilon/2)2^{\varepsilon/4}
 \le (1-\varepsilon/2)(1+\varepsilon/4)<1-\varepsilon/4,
\end{align*}
using convexity of $2^u$ on $[0,1]$. If $A=0$ this term vanishes. For the second term,
\begin{align*}
 Q&\le13/8,& m(\sqrt{1+w^2}-1)&=\frac{4x}{1+\sqrt{1+w^2}}\ge\frac95x,\\
 w\log(s/N)&\le w\log B_*\le\varepsilon/8\le x/16.
\end{align*}
Thus the second term is at most $2^{-x}=\varepsilon/4$, contradicting \eqref{eq:test}.
\end{proof}

\begin{proof}[Proof of \cref{thm:half-rank}]
For the lower bound take $\varepsilon=1-2\alpha$ in \cref{thm:fixed-table}. The prefactor $\varepsilon^2/(32n)$ is absorbed for all sufficiently large $n$ by taking $c_\alpha=\varepsilon/(32\sqrt x)$.

For the upper bound use the diagonal observation of de Wolf~\cite[p.~6]{dew06} for real symmetric Hadamard matrices. For even $n\ge2$, $H_n^2=NI$ and $H_n$ anticommutes with
$\left(\begin{smallmatrix}0&1\\-1&0\end{smallmatrix}\right)\otimes I_{N/2}$.
This invertible map exchanges the eigenspaces for the distinct roots $\pm2^{n/2}$, which therefore have equal dimension. Subtracting $2^{n/2}I$ changes $N$ entries and leaves rank $N/2$. For odd $n\ge3$, tensor the approximation for $H_{n-1}$ with $H_1$. This changes $2N$ entries and leaves rank $N/2$.
\end{proof}

\section{Explicit bounds and the ternary construction}
\label{sec:high}

The linear combination in \cref{lem:lift} costs a factor of order $\log N$ in column support for a fixed rank fraction below one half. At ranks $N/8$ and $N/4$ we can afford more spanning vectors. By taking tensor powers we can keep their supports smaller.

\subsection{Covering by translates of the kernel}
\label{sec:tensor-cover}

\begin{lemma}\label{lem:cover}
Let $F=A+E$ be as in \cref{sec:symmetry}, with $\rho=\rank A/N\in(0,1)$ and at most $D$ nonzeros per row and column of $E$. Then \eqref{eq:test} holds with
\begin{align*}
 \lambda=\frac{2\rho}{1-\rho},\qquad B=2D .
\end{align*}
\end{lemma}
\begin{proof}
We apply the spanning form of Vrana and Zuiddam's covering lemma~\cite[Lemma~3.7 and p.~25]{vz26}. For a positive integer $p$, consider $U=(\ker A)^{\otimes p}$ in the space $V=k^{G^p}$. Put $\beta=\dim U/\dim V=(1-\rho)^p$. For every subspace $W$ of $V$, \cref{lem:intersection} and the dimension formula give a translate with
\begin{align*}
 \operatorname{codim}(W+gU)&\le(1-\beta)\operatorname{codim} W .
\end{align*}
Here $g=g_1\otimes\cdots\otimes g_p$ acts independently in the $p$ coordinates. Starting from zero, at most $L_p=\lceil(1+p\ln N)/\beta\rceil$ translates span $V$, since the remaining codimension is at most $N^p e^{-\beta L_p}<1$.

For each chosen $g$ take the tensor product of the differences in \eqref{eq:commute},
\[
 J_g=\bigotimes_{i=1}^p(Ag_i-h_{g_i}A).
\]
Each factor agrees with $Ag_i$ on $\ker A$, has rank at most $2\rank A$ and has at most $2D$ nonzeros per column. Thus $J_g(U)=A^{\otimes p}(gU)$. Since the $gU$ span $V$, column bases of the $J_g$ together span a space containing $\operatorname{im}A^{\otimes p}$. They use at most $L_p(2\rank A)^p$ vectors, each with at most $(2D)^p$ nonzeros.

Repeat for the transpose. Prices add on products grouped at the four corners, so \cref{lem:triangles} gives
\begin{align*}
 pP_A(w,1)&\le Q\log\big(L_p(2\rank A)^p\big)+2pw\log(2D).
\end{align*}
Divide by $p$ and let $p$ grow at fixed $N$. Since $L_p^{1/p}\to1/(1-\rho)$, the logarithm in the first term after division tends to $\log(2\rho N/(1-\rho))$. Apply \eqref{eq:test} with $B=2D$.
\end{proof}

\begin{proposition}\label{prop:finite}
In characteristic different from two,
\begin{align}
 \Rig{H_n}{K}(N/8)&>N2^{\sqrt n/32} &&(n\ge1),\label{eq:eighth}\\
 \Rig{H_n}{K}(N/4)&>N2^{\sqrt n/1024} &&(n\ge3).\label{eq:quarter}
\end{align}
\end{proposition}
\begin{proof}
We first treat the two ranges $\sqrt n\ge z$ in the table below. Suppose that rank at most $\alpha N$ is achieved with at most $s=N2^{c\sqrt n}$ changes. Remove the errors on rows or columns with more than $D=2^{b+c\sqrt n}$ changes, adding back their contribution to the approximant. As in \cref{thm:fixed-table}, its new rank fraction is at most $\rho_0=\alpha+2^{1-b}$. Let $\lambda_0=2\rho_0/(1-\rho_0)$ and take $w=L/\sqrt n$.

\begin{center}
\begin{tabular}{cccccccc}
\toprule
$\alpha$ & $c$ & $b$ & $L$ & $z$ & $\lambda_0$ & $u$ & $v$\\
\midrule
$1/8$ & $1/32$ & $7$ & $2$ & $36$ & $18/55$ & $51/50$ & $9/5$\\
$1/4$ & $1/1024$ & $9$ & $5/2$ & $170$ & $130/191$ & $3/10$ & $3$\\
\bottomrule
\end{tabular}
\end{center}

The inequalities $1+t/2-t^2/8\le\sqrt{1+t}\le1+t/2$ for $t\ge0$ give
\begin{align*}
 \frac{2w\log(2D)}{Q}
 &\le 2L\left(c+\frac{b+1}{z}\right)<u,\\
 \frac{n(\sqrt{1+w^2}-1)-Lc}{Q}
 &\ge\frac{L^2/2-L^4/(8z^2)-Lc}{1+L/z+L^2/(2z^2)}>v.
\end{align*}
By \cref{lem:cover} the right side of \eqref{eq:test} is at most $\lambda_0 2^u+2^{-v}$. In the first row this is below $(18/55)\cdot2.03+0.29<1$. In the second it is below $(130/191)\cdot1.24+1/8<1$. Each comparison follows by raising to integer powers. The same contradictions hold if the new approximant vanishes.

For smaller $n$ we sharpen the block count from the introduction. Let $T=\pm H_j$ have order $t=2^j$. If changing $s'$ entries lowers its rank to at most $t-q$, where $1\le q\le t$ is an integer, then
\begin{align}
 s'&\ge q+\lfloor q^2/4\rfloor/t. \label{eq:block-count}
\end{align}
Every $a\times b$ submatrix of $T$ has rank at least $ab/t$, the Walsh analogue of Lokam's bound for real Hadamard matrices~\cite[Theorem~1]{dew06}. On the chosen rows a column basis has size $a$ by invertibility. A uniform translation of its indices in $\F_2^j$ preserves independence by changing only row signs. On average $ab/t$ basis columns then lie in the submatrix.

Each edit lowers rank by at most one, so $s'\ge q$. Choose any $u=\lfloor q/2\rfloor$ edits. Delete their rows and the columns of the other $s'-u$ edits. The remaining $a\times b$ submatrix is unchanged and hence has rank at most $t-q$. Thus
\begin{align*}
 t(t-q)&\ge ab\ge (t-u)b\ge (t-u)(t-s'+u).
\end{align*}
Rearranging gives $t(s'-q)\ge u(s'-u)\ge u(q-u)=\lfloor q^2/4\rfloor$, proving \eqref{eq:block-count}.

For \eqref{eq:eighth} with $n\ge4$, partition $H_n=H_2\otimes H_{n-2}$ into sixteen blocks of order $t=N/4$. For \eqref{eq:quarter} with $n\ge3$ use $H_1\otimes H_{n-1}$ and four blocks of order $t=N/2$. Each restricted approximant has rank at most $t/2$, so \eqref{eq:block-count} requires at least $9t/16$ changes per block. The totals are $9N/4>N2^{36/32}$ and $9N/8>N2^{170/1024}$, respectively. These cover $\sqrt n<z$. For \eqref{eq:eighth} at $n=3$ the sixteen order-two blocks require at least one change each. For $n=1,2$, the bound $N/8<1$ forces rank zero, so all $N^2$ entries must change.
\end{proof}

Alman~\cite[Lemma~4.5]{alm21} gives $\Rig{H_2}{K}(1)=4$. Indeed, interchanging the two bits of the column index turns $H_2$ into $2I-vv^\top$ for $v=(1,-1,-1,-1)^\top$, with the zero index first. Thus four changes suffice for rank one, explaining the exception in \eqref{eq:quarter}.

The uniform proof below uses \eqref{eq:eighth} throughout $3\le d<16$. For $5\le d<9$ one can double its exponent to $\sqrt n/16$ for all sufficiently large $n$. Indeed, use $\alpha=1/32$, $b=7$, $c=1/16$, $L=2$ in the same argument. The right side of \eqref{eq:test} is asymptotically at most $(6/61)2^{1/4}+2^{-15/8}<1$.

\subsection{General lower bound and matching ternary construction}

\begin{proof}[Proof of the lower bound in \cref{thm:high}]
Let $s$ be the minimum number of changes. Each of the four blocks of $H_1\otimes H_{n-1}$ has rank $N/2$. Since $N2^{-d}\le N/4$, each block requires at least $N/4$ changes. Thus $s\ge N$ and \eqref{eq:curve} gives the second bound. The relative loss is at most $\sqrt{8\sqrt2/d}$ since $2n-d\ge n$. This proves the assertion for $d\to\infty$.

For $d\ge16$ the second term exceeds $\sqrt{nd}/10$ since $\sqrt{8\sqrt2/16}<9/10$. For $3\le d<16$, use \eqref{eq:eighth} and $\sqrt d/2048<1/32$. For $2\le d<3$, use \eqref{eq:quarter} and $\sqrt d/2048<1/1024$.

For the character tables of \cref{thm:character} with $m\ge100$ and $9\le d\le m$, the bound $s>N2^{\sqrt{md}/10}$ also follows from \eqref{eq:high-rank} by taking $a=\min\{\sqrt{d/9},\sqrt m/10\}$, since $9a^2\le d$.
\end{proof}

In \cref{sec:tightness} the parity polynomial produced the low-rank matrix. Here it gives the sparse correction.

\begin{proof}[Proof of the upper bound in \cref{thm:high}]
Work over $\F_3$ and write $n=2k+\ell$ with $\ell\in\{0,1\}$. Pairing the first $2k$ coordinates gives $H_n=H_2^{\otimes k}\otimes H_\ell$, where $H_0=(1)$. Put
\[
 R_0=I-H_2,\qquad R_1=I+H_2.
\]
These are twice the projections onto the eigenspaces for $+2$ and $-2$, respectively, so each has rank two by the proof of \cref{thm:half-rank}. Since $-2=1$ in $\F_3$, we have $R_0-R_1=H_2$ and $R_0+R_1=2I$.

For $f\colon\{0,1\}^k\to\F_3$ define
\[
 M(f)=\sum_{z\in\{0,1\}^k} f(z)\,R_{z_1}\otimes\cdots\otimes R_{z_k}\otimes H_\ell.
\]
Each summand has rank at most $2^{k+\ell}$. For parity $p(z)=(-1)^{\sum_i z_i}$, expanding $(R_0-R_1)^{\otimes k}$ gives $M(p)=H_n$. For a monomial $z_S=\prod_{i\in S}z_i$, the factors of $M(z_S)$ before $H_\ell$ are $R_1$ on $S$ and $R_0+R_1=2I$ elsewhere. Hence each row and column of $M(z_S)$ has at most $2^\ell4^{\abs S}$ nonzeros.

Apply \cref{lem:parity} to $k$ independent uniform bits with $\varepsilon=2^{-d}$. The resulting polynomial $g$ differs from $p$ on at most $2^{k-d}$ inputs. Set $E=M(g)$ and $A=H_n-E=M(p-g)$. Counting the nonzero summands gives
\[
 \rank A\le 2^{k-d}\cdot 2^{k+\ell}=N2^{-d}.
\]
Summing the support bounds over the monomials of $g$ gives at most
\[
 2^{C_0\sqrt{kd}}\cdot 2^\ell4^{C_0\sqrt{kd}}\le 2^{4C_0\sqrt{nd}}
\]
nonzeros per row and column of $E$, since $\ell\le1\le C_0\sqrt{nd}$. This proves the upper bound with $C=4C_0$.
\end{proof}

\PaperPrintBibliography

\clearpage
\section*{AI methodology and background}

HW initiated our study of Walsh--Hadamard rigidity over $\F_3$. By early December 2026, HW had used GPT~6.2 Astra (OpenAI) to obtain the lower bound $\Rig{H_n}{\F_3}(r)=\Omega(N^2n^2/r)$ for $n^2\le r\le 2^{cn^{1/3}\log n}$, where $c>0$ is an absolute constant.

Over the following week, YC, HQ, and HW used Claude Fable~5.2 and Claude Opus~5.5 (Anthropic) together with GPT~6.2 Astra to extend this bound to $n^2\le r\le N^{1-\varepsilon}$ for every fixed $0<\varepsilon<1$ and every fixed finite field of odd characteristic. At $r=2^{\sqrt n}$, the fraction $n^2/r$ still tends to zero.

YC built on this work with GPT~6.3 Astra. By mid-December, YC had obtained the $N^2/512$ lower bound at the same rank by geometric interpolation (\cref{thm:rigidity}).

Throughout this work, we relied on a suite of skills developed by YC for proof discovery, critical evaluation, and the systematic organization of prior work and findings. We also used GPT~6.3~Astra to complete the proofs, search the literature, run computational checks, and draft and revise the entire manuscript. We developed the formal proofs with AI assistance and checked them in Lean~4. The authors take full responsibility for the contents of this paper.

\PaperEndMatter

\end{document}